\pdfoutput=1
\documentclass[10pt,a4paper]{article}

\usepackage{arxiv}
\usepackage[utf8]{inputenc}
\usepackage[T1]{fontenc}
\usepackage{amsmath,amssymb,amsfonts}
\usepackage{graphicx}
\usepackage{booktabs}
\usepackage[numbers,sort&compress]{natbib}
\usepackage{hyperref}
\usepackage[nameinlink,capitalize]{cleveref}

\graphicspath{{figures/}}

\title{A protocol for determining SEI growth exponents,
and a falsification test for anomalous transport}

\author{%
  Conrard Giresse Tetsassi Feugmo\textsuperscript{1,2,*}\\[4pt]
  \small\textsuperscript{1}Department of Chemistry, University of Waterloo,
  Waterloo, Ontario N2L 3G1, Canada\\
  \small\textsuperscript{2}Department of Physics and Astronomy, University of Waterloo,
  Waterloo, Ontario N2L 3G1, Canada\\[2pt]
  \small\textsuperscript{*}Corresponding author: \href{mailto:cgtetsas@uwaterloo.ca}{cgtetsas@uwaterloo.ca}
}

\date{}

\begin{document}

\maketitle

\begin{abstract}
Solid-electrolyte interphase (SEI) growth is usually summarised by a power
law $d(t)\sim t^{n}$, and values of $n$ below $\tfrac12$ are read as
evidence of anomalous transport, often modelled by a time-fractional Stefan
problem in which $n=\alpha/2$. We provide open tools to test such claims: confidence intervals that allow for the
strong serial correlation of growth residuals (a block bootstrap calibrated by simulation); a
calibrated Monte Carlo test of whether a record is a power law at all; and a
falsification criterion for the fractional-Stefan class, which requires
$n\le\tfrac12$. We apply them to coulometric titration time analysis (CTTA) of
lithium metal against solid electrolytes. The residuals are strongly correlated
(lag-one autocorrelation $0.981$ on the densest series),
and the calibrated intervals are $3.1$ to $19$ times wider than the usual
ones. Even so, two reasonable fitting conventions give non-overlapping
$95\,\%$ intervals on three of nine series. Models without memory whose growth tends to
exactly $\sqrt{t}$ give apparent exponents from $0.10$ to $1.00$ over a
realistic window, and two runs of the same condition differ by $0.119$, more
than the whole $25\to40\,^{\circ}$C effect ($0.004$). The criterion rules out
the fractional-Stefan class on three of nine series, five if either convention
may trigger it. One series, Li$_{10}$GeP$_2$S$_{12}$, allows a positive
identification: its local slope falls from $1.002$ to $0.259$ ($p=0.001$), and
an electron-transport-limited growth law predicts it better than a power law by
a factor of $11.7$ at the deepest split, and by $1.7$ even at equal parameter
count. To our knowledge this is the first identification of
electron-transport-limited SEI growth at a lithium-metal/solid-electrolyte
interface. An exponent should be reported with its fitting convention and a
robust interval, and is not on its own evidence of a mechanism.
\end{abstract}

\textbf{Keywords:} solid electrolyte interphase, growth kinetics, identifiability, block bootstrap, anomalous diffusion, solid-state batteries

\section{Introduction}

That a passivating layer thickens as the square root of time is among the oldest
quantitative statements in the chemistry of surfaces. It follows from
diffusion-limited transport through the layer, it underlies the Deal--Grove
treatment of silicon oxidation~\citep{DealGrove1965}, and it was carried into
battery science with the SEI model of~\citet{Peled1979}, later given a
quantitative capacity-fade theory by~\citet{PinsonBazant2013}. The modern form
of the argument is unchanged: measure the layer thickness, or a proxy for it, against
time; fit $d(t)\sim t^{n}$; and read the fitted $n$ as a signature of the
rate-limiting process. $n=\tfrac12$ means diffusion control, $n=1$ means
interface kinetics, and $n<\tfrac12$ is increasingly read as evidence of
\emph{anomalous}, subdiffusive transport, formalised either through a
concentration-dependent diffusivity or through a time-fractional model in which
the front obeys $s(t)=c_1t^{\alpha/2}$~\citep{KubicaRyszewska2021,
RoscaniSantillan2014}. Which transport process actually limits growth has been
the subject of a sustained modelling effort, in which the candidate limiters are
solvent diffusion, electron conduction and electron
tunnelling~\citep{Single2018,Kolzenberg2020,Kobbing2023}; the exponent is
routinely used as the evidence that selects among them.

The practice is not occasional. Square-root growth is reported, assumed, or
fitted across storage and cycling studies spanning two decades and several
chemistries~\citep{Broussely2001,Wright2002,Smith2010,Fathi2014}, and
\citet{Gasper2021} found the same reliance on algebraic life models when they
tested them statistically.

\citet{Attia2020} put this practice under scrutiny: across
seven published datasets the fitted exponent ranged from $0.011$ to $0.68$, and
in only one of seventeen series did the $95\,\%$ interval contain $\tfrac12$.
Their conclusion was a methodological one: that the applicability of the
square-root law must be evaluated for each dataset individually rather than
assumed. This paper takes up that call in two respects they could not.

The first is statistical. Growth records are cumulative and smooth, so the
residuals of a growth-law fit are strongly autocorrelated. Every interval we are
aware of in this literature (the profile-likelihood intervals of
\citet{Attia2020}, the resampling bootstrap of~\citet{Gasper2021}) treats the
residuals as independent. That assumption inflates the effective sample size by
more than an order of magnitude and produces intervals that are correspondingly
too tight. Block bootstrap methods for exactly this situation are standard in
econometrics and hydrology~\citep{Kunsch1989,PolitisRomano1994}; to our
knowledge they have not been applied to growth-kinetics fitting. We apply them,
show that at the effective sample sizes found here the block bootstrap itself
still produces intervals that are too narrow, and calibrate it by simulation;
that is the methodological contribution here.

The second is the system. The records analysed by~\citet{Attia2020} are all
liquid-electrolyte cells. Coulometric titration time analysis~\citep{Aktekin2023} resolves parasitic charge on lithium metal against
\emph{solid} electrolytes at microampere-hour resolution, giving a family of
comparable series across three electrolytes, three temperatures and two current
collectors, a natural test bed for the question of how well an exponent is
determined, because several of its series are replicates or near-replicates of
one another.

What this paper contributes is a set of instruments and a prescription for
using them. We do not claim the published exponents are wrong. We claim that
until now there has been no way to say how well any of them is determined, that
the tools below settle the question series by series, and that what limits the
answer is less measurement noise than choices the analyst makes and can report. Section~\ref{sec:data} describes the
data and its provenance, including several defects that matter.
Section~\ref{sec:methods} sets out the estimators. Section~\ref{sec:results}
gives the results, and Section~\ref{sec:discussion} what we think they mean for
practice.

\section{Data}\label{sec:data}

All measurements are the published source data of~\citet{Aktekin2023}. We use
nine independent series: Li$_6$PS$_5$Cl against lithium metal at $10$, $25$ and
$40\,^{\circ}$C, with a second, denser $25\,^{\circ}$C record; the electrolytes
Li$_{10}$GeP$_2$S$_{12}$ (LGPS), Li$_3$PS$_4$ (LPS) and
Li$_7$La$_3$Zr$_2$O$_{12}$ (LLZO); and copper and nickel current collectors.
Series lengths run from $28$ to $467$ points and observation windows from $2.34$
to $3.43$ decades.

These interphases are not uncharacterised. Argyrodite in contact with lithium
metal decomposes to a mixture whose growth has been followed
directly~\citep{Wenzel2018}, and its growth kinetics have since been measured by
the group that produced the present data~\citep{Riegger2023}. \citet{Burton2025} attribute the continued growth on
Li$_6$PS$_5$Cl to lithium diffusion through a gradient of partially lithiated
phosphorus species. The LGPS interface is the least stable of the three:
\citet{Wenzel2016} observed its interphase growing as the square root of time
and read this as diffusion control, and its degradation is reviewed
in~\citep{Zheng2023}; LLZO against lithium is comparatively stable, and
its electrode kinetics were established early~\citep{Buschmann2012}. What is
missing from this body of work is not characterisation but an agreed statement
of how well the growth exponent itself is determined, which is what the
instruments below supply.

Four features of the published file bear on the analysis and are, so far as we
can tell, undocumented.

\begin{enumerate}
\item Three of the twelve column pairs are the same array. The
  $25\,^{\circ}$C Li$_6$PS$_5$Cl record appears identically in the temperature
  series, the electrolyte comparison and the current-collector comparison.
  Counting columns rather than series inflates the sample from nine to eleven.
\item The aluminium current-collector series has time increments uniform to one
  part in $10^{16}$. It is reconstructed or idealised rather than measured, and
  we exclude it.
\item The LLZO series repeats one timestamp ($24.902$\,h appears twice, with the
  accumulated charge still increasing).
\item No $-20\,^{\circ}$C series is present in the file, although the text
  discusses one.
\end{enumerate}

We work throughout in accumulated parasitic charge $Q(t)$, which is what CTTA
measures. The thicknesses quoted in the source (\emph{e.g.,} ${\approx}540$\,nm
after $400$\,h at $25\,^{\circ}$C) are obtained from $Q$ by assuming complete
conversion to Li$_3$P${+}5$Li$_2$S${+}$LiCl and a planar, non-porous film, which
gives $9$\,nm per $\mu$Ah\,cm$^{-2}$. That inference carries assumptions the
same paper's microscopy partly contradicts (the film is layered and laterally
heterogeneous), and no uncertainty is attached to it. Since $Q$ and $d$ differ by
a constant factor under those assumptions, the exponent is unaffected; the
absolute thickness is not, and we do not rely on it.

\section{Methods}\label{sec:methods}

\subsection{Four fitting conventions}

\begin{figure}[t]
\centering
\includegraphics[width=\linewidth]{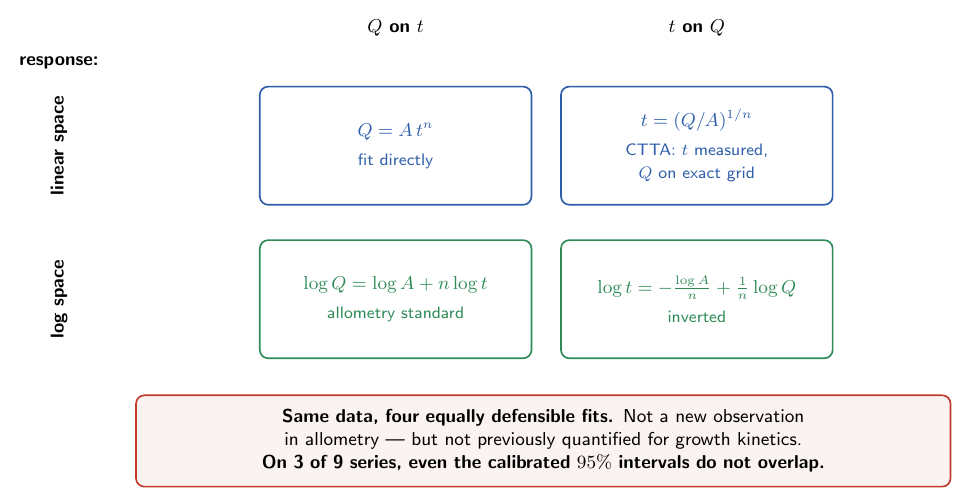}
\caption{The four fitting conventions of \eqref{eq:forward}, crossed with which
variable is treated as the response. CTTA measures $t$ against an exact charge
grid $Q$, making $t$-on-$Q$ (right column) arguably the correct direction; log
space (bottom row) is the allometry-literature default for a quantity spanning
decades. Applied to the same data, the two $t$-on-$Q$ conventions (linear
and log space) give non-overlapping $95\,\%$ intervals on three of the nine series studied here
(Table~\ref{tab:conv}).}
\label{fig:conventions}
\end{figure}

A power-law growth law can be fitted in at least four ways that a competent
analyst might choose, differing in the error model and in which variable is
treated as the response:
\begin{equation}
\text{(i) } Q = At^{n},\quad
\text{(ii) } \log Q = \log A + n\log t,
\label{eq:forward}
\end{equation}
each of which may be inverted to regress $t$ on $Q$. In CTTA the accumulated
charge sits on an exact $1\,\mu$Ah titration grid and the \emph{time} is
measured, so regressing $t$ on $Q$ is arguably the correct direction; fitting in
log space is the standard choice for a quantity spanning decades and is what the
allometry literature settled on for multiplicative error~\citep{KerkhoffEnquist2009,Xiao2011}. We report all four (Fig.~\ref{fig:conventions})
and treat the spread between them as a systematic uncertainty. That the fitted
exponent depends on this choice is not a new observation (it is well
established in allometry~\citep{Warton2006,Xiao2011}), but we are not aware of
its being quantified for growth kinetics. We stress that the situation differs
from power-law \emph{distribution} fitting~\citep{Clauset2009}, where the
object is a tail exponent of a probability density rather than a deterministic
curve with autocorrelated residuals.

\subsection{Serial-correlation-robust intervals}

Let $r_i$ be the residuals of a fit in the chosen convention. We estimate the
integrated autocorrelation time $\tau$ and the effective sample size
$N_{\text{eff}}=N/(2\tau+1)$, and construct intervals by a moving-block
bootstrap~\citep{Kunsch1989} with block length set from $\tau$. Choosing that
length is itself a studied problem~\citep{BuhlmannKunsch1999,PolitisWhite2004}.
We report the
inflation factor, the ratio of the bootstrap interval width to the naive
least-squares width, as the quantity of practical interest.

The interval is not sensitive to that block length over the range in which the
resampling is meaningful. On the densest series the rule selects $71$ points of
$221$; halving it to $35$ moves the inflation factor from $4.48$ to $4.42$. The
interval collapses only once the block approaches the series length, where too
few blocks remain to resample, which is a degeneracy of the procedure rather
than a property of the data.

The bootstrap does not, by itself, reach its nominal coverage here. With an
effective sample size near six, a series holds only a few independent blocks,
and the resampled intervals come out too narrow. We therefore calibrate each
interval by simulation. For each series and convention we draw $300$ synthetic
records from the fitted power law, adding phase-randomised surrogates of the
measured residuals, which keep their power spectrum and hence their
autocorrelation. Each synthetic record receives a block-bootstrap interval, and
we find the factor by which these intervals, scaled about their point
estimates, must be widened for $95\,\%$ of them to contain the true exponent.
The real interval is widened by the same factor. With independent noise in place
of the surrogates the uncalibrated bootstrap covers $92\,\%$, close to nominal,
so the shortfall comes from the correlation; with the surrogates it covers
between $53$ and $89\,\%$, and the widening factors run from $1.2$ to $3.1$.
All intervals quoted below are calibrated unless stated otherwise.

A reader may ask why the correlation is not removed by differencing. It cannot
be. The accumulated charge sits on an exact titration grid, so the differenced
charge is constant by construction and carries no information at all; what is
measured is the time increment, whose relative scatter is much larger than that
of the level, so an exponent estimated from it would be far less precise.
Differencing also changes the estimand. The growth law is a statement about the
level $Q(t)$, and it is the exponent of the level that the literature reports
and whose interval we want to report correctly. The correlation comes from the
quantity being fitted, so no transformation can remove it.

\subsection{Is it a power law at all?}

The local log--log slope $\mathrm{d}\ln Q/\mathrm{d}\ln t$ is constant for a
power law and varies otherwise. A fixed threshold on its variation is not a
test, because the variation scales with the noise: a very precise record with
mild curvature can exceed a threshold that a noisy straight record does not
reach. We therefore compare the observed slope variation against a Monte Carlo
null generated from a true power law at the same sampling and the same noise,
estimating the noise from the high-frequency component of the residuals so that
the smooth part is not mistaken for scatter.

\subsection{Memoryless confounders}

To ask what an exponent can identify, we generate growth curves from mechanisms
that contain no memory and no fractional derivative, and fit them exactly as a
measured record would be fitted: (i) the classical one-phase Stefan problem at
Stefan number $\beta$ and initial thickness $\delta_0$; (ii) a
concentration-dependent diffusivity $D(c)=D_0c^{m}$, which~\citet{FalciniGarraVoller2019}
showed is interchangeable with a fractional treatment; (iii) the electron-transport
regime model of~\citet{Kolzenberg2020}; and (iv) a two-layer film with an internal
interface. Three of these four are \emph{asymptotically} exactly $\sqrt{t}$.

\subsection{Model comparison}

Finally we ask whether a mechanistic law describes the records better than a
power law, scoring by forward-chaining cross-validation: fit the first fraction
of a record, predict the remainder, score in log space. This is extrapolation
rather than interpolation (what a growth law exists to do), and it assumes
nothing about independence. Model selection by cross-validation is known to be sensitive
to the splitting ratio~\citep{Yang2006,ArlotCelisse2010}, and we vary it
deliberately.

All computations are performed with the open \texttt{nlstefan} package released
with this paper.

\section{Results}\label{sec:results}

\subsection{Residual autocorrelation and the effective sample size}

\begin{figure}[t]
\centering
\includegraphics[width=\linewidth]{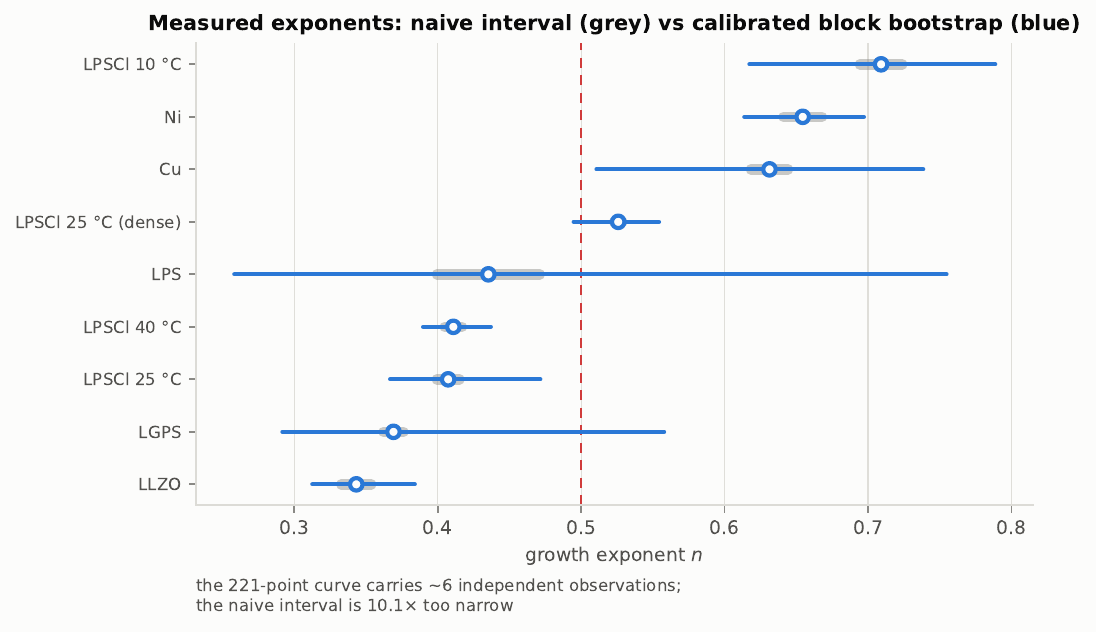}
\caption{Fitted exponents with naive intervals (grey) and calibrated
moving-block bootstrap intervals (blue), linear-space convention. The dashed line marks $\tfrac12$.}
\label{fig:F2}
\end{figure}

On the densest series ($N=221$) the lag-one autocorrelation of the
residuals is $0.981$: they are smooth and systematic, not scatter. The
effective sample size is $6.2$. The
naive $95\,\%$ interval on $n$ is $[0.5229,0.5288]$, of half-width $0.003$; the
uncalibrated block-bootstrap interval is $[0.512,0.538]$, of half-width
$0.013$ (an inflation of $4.5$), and the calibrated interval is
$[0.495,0.554]$, of half-width $0.030$ (an inflation of $10.1$). Across the nine
series the calibrated inflation ranges from $3.1$ to $19$ (Fig.~\ref{fig:F2}).
All nine naive intervals exclude $\tfrac12$; three calibrated intervals (the
dense $25\,^{\circ}$C record, LGPS and LPS) do not.

\subsection{The convention spread, measured}

With each convention given its own serial-correlation-robust interval, the
linear-space and log-space intervals do not overlap on three of nine series
(Table~\ref{tab:conv}). For LGPS they are $[0.292,0.558]$ and $[0.590,0.897]$;
for LLZO, $[0.313,0.384]$ and $[0.472,0.863]$. For Li$_6$PS$_5$Cl at
$40\,^{\circ}$C the gap is small, $0.006$, but it persists across simulation
seeds. Before calibration six series appeared not to overlap; three of those
did so only because their intervals were too narrow.

\begin{table}[t]
\caption{Calibrated block-bootstrap $95\,\%$ intervals for $n$ under two conventions
(regressing $t$ on $Q$, in linear and in log space). LPSCl: Li$_6$PS$_5$Cl.}
\label{tab:conv}
\begin{tabular*}{\linewidth}{@{}llll@{}}
\toprule
Series & linear space & log space & overlap \\
\midrule
LPSCl $25\,^{\circ}$C (dense) & $[0.495,0.554]$ & $[0.501,0.543]$ & yes \\
LPSCl $10\,^{\circ}$C & $[0.617,0.789]$ & $[0.532,0.654]$ & yes \\
LPSCl $25\,^{\circ}$C & $[0.367,0.472]$ & $[0.451,0.469]$ & yes \\
LPSCl $40\,^{\circ}$C & $[0.390,0.437]$ & $[0.443,0.517]$ & \textbf{no} \\
Cu & $[0.511,0.738]$ & $[0.471,0.580]$ & yes \\
Ni & $[0.614,0.697]$ & $[0.577,0.678]$ & yes \\
LGPS & $[0.292,0.558]$ & $[0.590,0.897]$ & \textbf{no} \\
LPS & $[0.258,0.755]$ & $[0.486,0.696]$ & yes \\
LLZO & $[0.313,0.384]$ & $[0.472,0.863]$ & \textbf{no} \\
\bottomrule
\end{tabular*}
\end{table}

On these three series, two analysts, each doing everything correctly and each
quoting a calibrated interval, would report statistically incompatible exponents
from the same measurements. We regard this as the central result.

\subsection{A repeatability check}

Li$_6$PS$_5$Cl at $25\,^{\circ}$C appears twice in the source, measured
independently. In the linear-space convention the two runs give $n=0.526$ and
$n=0.407$, a difference of $0.119$. The entire effect of raising the temperature
from $25$ to $40\,^{\circ}$C in the same convention is $0.407\to0.411$, or
$0.004$. The discrepancy between the repeats is thirty times the effect it would
be used to measure. Two runs are one comparison, not a variance estimate, so
$0.119$ is not a reproducibility floor in the statistical sense; it is the only
direct evidence the dataset offers on repeatability, and it is an order of
magnitude larger than the effect the same data are used to report.

\subsection{What memoryless mechanisms can produce}

\begin{figure*}[t]
\centering
\includegraphics[width=\linewidth]{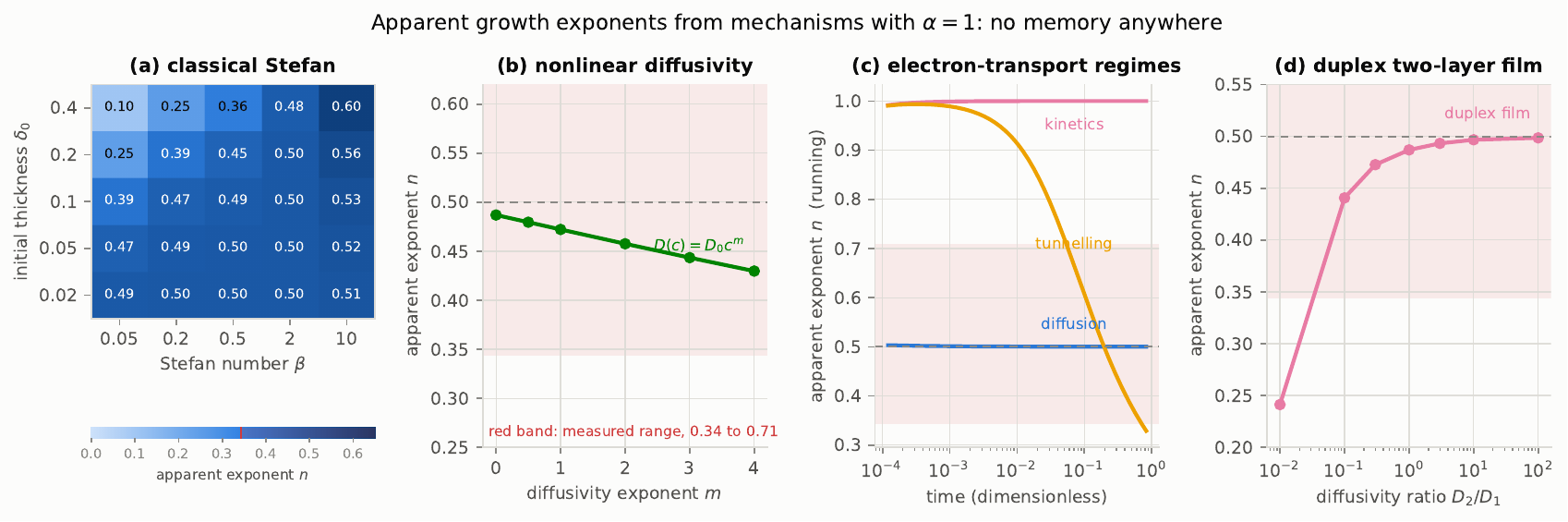}
\caption{Apparent exponents from mechanisms containing no memory. All panels
have $\alpha=1$.}
\label{fig:F1}
\end{figure*}

Fig.~\ref{fig:F1} collects apparent exponents from the four confounders, all at
$\alpha=1$. Over plausible parameters they span $0.103$ to $1.000$, which
contains the entire measured range. The Stefan-number panel alone spans $0.10$
to $0.60$ through the initial thickness $\delta_0$, an effect known in closed
form in the oxidation literature~\citep{Pieraggi1987}.

The sharper point is that three of the four are asymptotically \emph{exactly}
$\sqrt{t}$. For $D(c)=D_0c^{m}$ the quasi-steady balance gives
$\delta^2=\delta_0^2+2\beta D_0t/(m+1)$, so $m$ rescales an effective
diffusivity and nothing else; for the two-layer film the partition freezes once
quasi-steady and the stack behaves as a single layer of harmonic-mean
diffusivity. Their apparent exponents differ from $\tfrac12$ only because the
observation window is finite. The exponent is thus in part a property of the
window rather than of the transport.

\subsection{Which series depart from a power law}

\begin{figure*}[t]
\centering
\includegraphics[width=\linewidth]{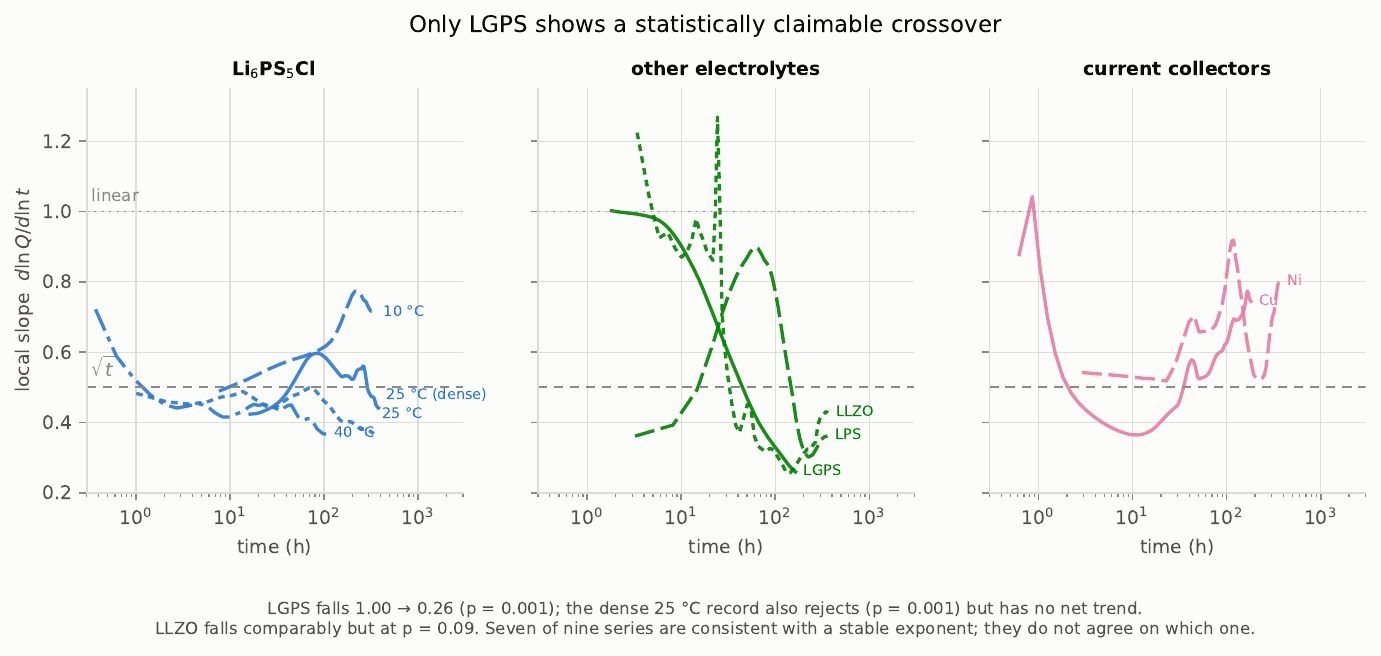}
\caption{Local log--log slopes, grouped by material. Under the calibrated Monte
Carlo test, LGPS shows a monotone crossover ($p=0.001$); the dense
$25\,^{\circ}$C Li$_6$PS$_5$Cl record also rejects a power law ($p=0.001$) but
has no net trend.}
\label{fig:F3}
\end{figure*}

Against a calibrated null, two of nine series reject the power-law hypothesis,
both at $p=0.001$, and for different reasons. LGPS shows a monotone crossover:
its local slope falls from $1.002$ to $0.259$. The dense $25\,^{\circ}$C
Li$_6$PS$_5$Cl record shows no net change (its slope rises from $0.42$ to
$0.60$ and returns to $0.44$); it is precise enough that this mild curvature is
detectable, which is the case the calibrated test was built for. LLZO falls
comparably to LGPS but at $p=0.094$; LPS shows no net fall at all. A fixed
threshold on slope variation disagrees with the calibrated test in both
directions, which is why we do not use one. Seven of nine series are therefore
consistent with a stable exponent,
in agreement with the intra-series stability reported by~\citet{Attia2020}: they
simply do not agree with one another on its value (Fig.~\ref{fig:F3}).

\subsection{Model comparison across the nine series}

\begin{figure*}[t]
\centering
\includegraphics[width=\linewidth]{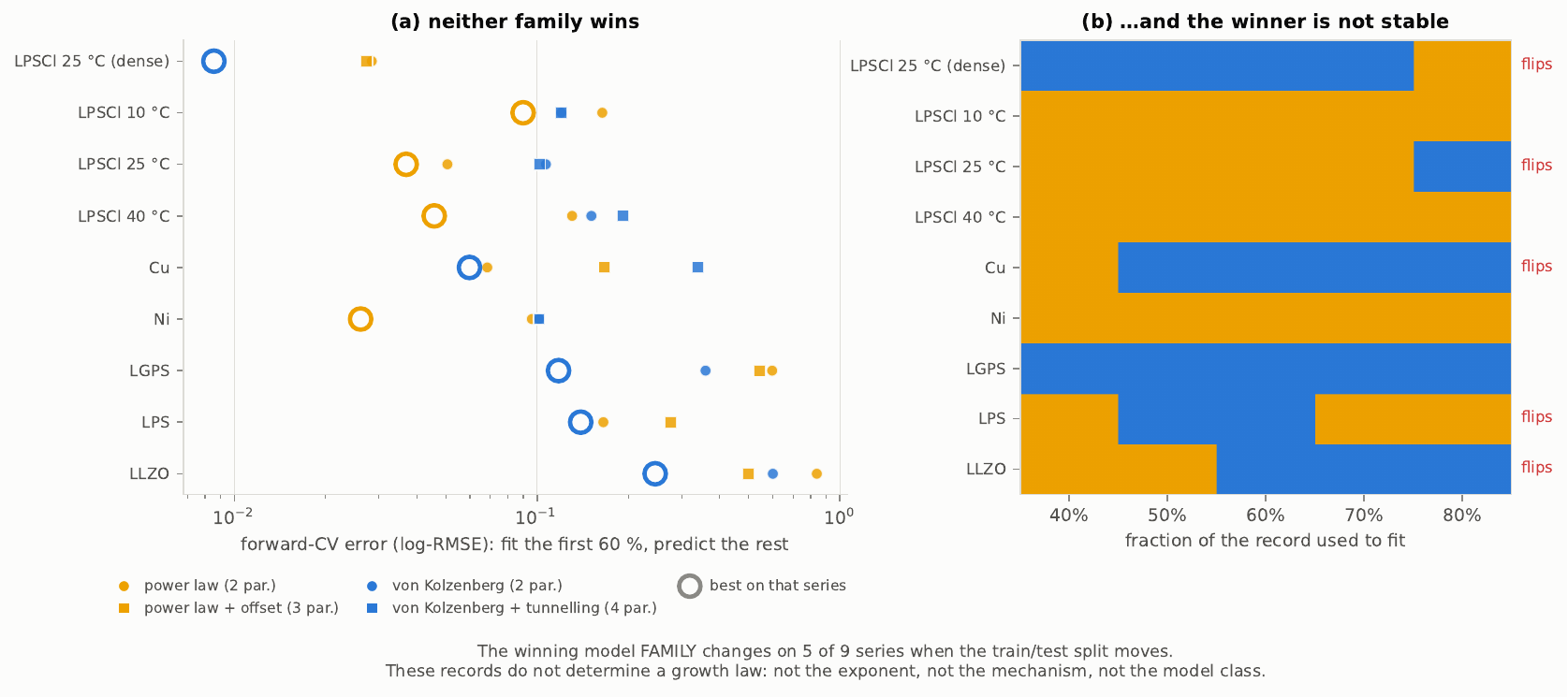}
\caption{Forward-chaining cross-validation. (a) Neither family dominates.
(b) Which family wins, as the training fraction varies.}
\label{fig:F7}
\end{figure*}

Under forward-chaining cross-validation neither model family dominates: at a
$60\,\%$ split the mechanistic law wins on five series and the power law on
four, and at equal parameter count the mechanistic law wins on five of nine.
Moving the split from $40\,\%$ to $80\,\%$ changes which family wins on five
series. Rather than a win count, which invites the objection that ties flip by
chance, we report the magnitude at the deepest split tested ($80\,\%$),
comparing the best model of each family: LGPS prefers the mechanistic law by a
factor of ten ($11.7$ against the two-parameter power law of
Table~\ref{tab:lgps}), a preference that grows
monotonically from a factor of two at the shallowest split; Li$_6$PS$_5$Cl at
$40\,^{\circ}$C and nickel prefer the power law by a factor of six, and copper
is tied to within $5\,\%$. Different series prefer different families
\emph{decisively}, and no single law describes the set (Fig.~\ref{fig:F7}).

\subsection{The LGPS crossover is electron-transport limited}

The criterion above says when the fractional model must be rejected. LGPS is the
series on which something can be positively identified instead, and it is worth
saying what.

The mechanism is not new, and it did not arrive all at once.
\citet{Single2018} argued that continued SEI growth requires a transport path
through the film rather than a reaction at its surface, and identified electron
conduction as that path; \citet{Kobbing2023} later weighed electron diffusion
against solvent diffusion as the limiting process. Between them,
\citet{Kolzenberg2020} model SEI growth as three
resistances in series, kinetic, diffusive with migration, and electron
tunnelling through the film (later reduced to a four-parameter form fitted to
aging data~\citep{vonKolzenberg2022}),
\begin{equation}
\frac{\mathrm{d}L}{\mathrm{d}t}=
\left[\frac{1}{k_{\text{kin}}}
     +\frac{L}{D_{\text{diff}}\left(1+L/L_{\text{mig}}\right)}
     +\frac{e^{L/L_{\text{tun}}}}{k_{\text{tun}}}\right]^{-1},
\label{eq:kolz}
\end{equation}
and the tunnelling resistance grows \emph{exponentially} with thickness. Once
the film passes $L_{\text{tun}}$ that path shuts off and the slower of the
remaining two takes over, which produces a crossover from fast early growth
towards diffusive growth. What is new here is the identification of that
mechanism at the interface between lithium metal and a \emph{solid}
electrolyte. The model was developed for, and has been tested on,
liquid-electrolyte cells. On the cathode side of LGPS, \citet{Zuo2021} found
degradation kinetics that a Wagner-type model attributes to electronic
transport, so an electron-transport limit is not new to solid electrolytes; at
the lithium-metal side it has not, to our knowledge, been identified.
\citet{Wenzel2016} reported square-root growth for Li|LGPS from time-resolved
measurements; the present record, from a different technique and time window,
shows instead a slope falling from $1.002$ to $0.259$, which no single power law
describes. That the transferable quantity should
be the growth-limiting transport path rather than the exponent is consistent
with the kinetics reported for argyrodite by~\citet{Riegger2023}, measured on
the same apparatus as the present data.

Table~\ref{tab:lgps} scores \eqref{eq:kolz} against a power law on LGPS by
forward-chaining cross-validation. Two features matter more than the headline.

\begin{table}[t]
\caption{Cross-validated log-RMSE on LGPS against training fraction. ``kin+diff''
is \eqref{eq:kolz} without the tunnelling term (two parameters, as for the power
law); ``full'' adds it (four).}
\label{tab:lgps}
\begin{tabular*}{\linewidth}{@{}lllll@{}}
\toprule
split & power law & kin+diff & full & power law / full \\
\midrule
$0.4$ & $0.657$ & $0.486$ & $0.330$ & $2.0$ \\
$0.5$ & $0.630$ & $0.404$ & $0.197$ & $3.2$ \\
$0.6$ & $0.597$ & $0.360$ & $0.117$ & $5.1$ \\
$0.7$ & $0.559$ & $0.331$ & $0.071$ & $7.9$ \\
$0.8$ & $0.517$ & $0.312$ & $0.044$ & $11.7$ \\
\bottomrule
\end{tabular*}
\end{table}

First, the mechanism wins \emph{at equal parameter count}. Dropping the
tunnelling term leaves two free parameters, the same as the power law, and it
still predicts better at every split, by $1.35$ to $1.69$. The preference is
therefore not bought with degrees of freedom, which is the first objection such
a comparison invites.

Second, the tunnelling term is what carries the fit. Adding it improves the
deepest split from $0.312$ to $0.044$, a further factor of seven. So LGPS is not
merely consistent with a mechanistic law; it is specific evidence for an
electron-transport limitation, which is the one ingredient a power law cannot
imitate. The fitted crossover scale, $L_{\text{tun}}=0.083$ in units of the
accumulated charge, places the shutoff inside the observed window, and that is
where the measured local slope falls, from $1.002$ to $0.259$
(Section~\ref{sec:results}).

The preference also strengthens monotonically with the training fraction,
$2.0\to3.2\to5.1\to7.9\to11.7$. A model that merely interpolated well would not
behave this way: predicting further ahead from more history is the regime in
which a wrong growth law degrades fastest, and this one improves.

\subsection{A falsification criterion for the fractional model}

A time-fractional Stefan model has
$s(t)=c_1t^{\alpha/2}$~\citep{KubicaRyszewska2021,RoscaniSantillan2014}, so $\alpha\in(0,1]$ implies
$n\le\tfrac12$ strictly. Three of nine series (Li$_6$PS$_5$Cl at
$10\,^{\circ}$C, Cu and Ni) have calibrated lower bounds above
$\tfrac12$ in the linear-space convention, the one arguably correct for CTTA
data (Section~\ref{sec:methods}), and are therefore outside that model
class; the count rises to five if either convention is allowed to trigger
the exclusion (adding LGPS and, by a margin of $0.001$, the dense
$25\,^{\circ}$C record). We stress two limits. The scaling is not new, and neither is the
inference from sub-$\tfrac12$ exponents to subdiffusion,
which~\citet{Attia2020} already raise, and the exclusion bounds the range
$\alpha\in(0,1]$ in which the fractional-Stefan literature works, not fractional
models generally: $\alpha\in(1,2)$ gives $n>\tfrac12$. What is contributed here
is only the pairing of the criterion with an interval robust enough to make the
rejection meaningful.

\section{Discussion}\label{sec:discussion}

Our results are a continuation of~\citet{Attia2020} rather than a challenge to
it. They asked for per-dataset evaluation of the $t^{0.5}$ law; we supply the
instruments that make such an evaluation conclusive, by adding the two
ingredients their analysis could not include: an interval that survives serial
correlation, and an explicit account of the analyst's choice of fitting
convention. With both in hand the determination of an exponent becomes
quantitative, and on a solid-state system it can be compared directly against
the difference between competing physical explanations.

Three recommendations follow. None needs new measurements.

\emph{Report the convention.} A fitted exponent without its fitting convention
is not reproducible. Where the spread across conventions is material, as it is
for three of the nine series here, report it as a systematic uncertainty.

\emph{Report a serial-correlation-robust interval.} A least-squares interval on
a growth-law exponent is too narrow by a factor of three to nineteen, and at
these sample sizes a block bootstrap alone does not fully correct it; calibrate
the interval by simulation. The correction requires no new measurements.

\emph{Do not infer a mechanism from an exponent alone.} Memoryless models with
exactly parabolic asymptotics produce apparent exponents across the whole
observed range. Where a mechanism is to be identified, the discriminating
information in this literature has come from the potential and
state-of-charge dependence rather than from the time exponent, and LGPS
illustrates what a positive identification looks like: a significant crossover
\emph{and} a preference for a mechanistic law at every split tested.

The main limitations are that this is one experimental campaign, that the
thickness scale rests on an unvalidated stoichiometric conversion, and that our
confounder set is illustrative rather than exhaustive. The methods are not new
in themselves (block bootstrap, simulation calibration, calibrated null testing and split-sensitivity
analysis are all standard elsewhere), and the contribution is their application,
together, to a literature that has not used them.

\section{Conclusion}

This paper supplies three instruments for growth-law analysis and a
prescription for their use: serial-correlation-robust intervals, a calibrated
test of power-law adequacy, and a criterion that the fractional-Stefan class can
fail. Together they make the determination of a growth exponent a question that
can be answered rather than assumed.

Applied to nine solid-state series they show that residual autocorrelation makes
conventional intervals too narrow by factors of three to nineteen, that two
defensible fitting conventions give non-overlapping intervals on three of nine
series, that two repeats of one condition differ by thirty times the temperature
effect, and that memoryless mechanisms with parabolic asymptotics reproduce the
entire observed range of exponents. The criterion excludes the fractional class
on three of the nine, and Li$_{10}$GeP$_2$S$_{12}$ meets every requirement for a
positive mechanistic identification.

Reported with its convention and a robust interval, a growth exponent is a
usable measurement. Reported alone, it is not yet evidence of anomalous
transport.

\section*{Data and code availability}
All analysis is implemented in the open \texttt{nlstefan} package. The
measurements are the published source data of~\citet{Aktekin2023}.

\section*{Acknowledgements}
C.G.T.F.\ acknowledges the support of the Natural Sciences and Engineering
Research Council of Canada (NSERC) [RGPIN-2024-03989]. This research was enabled
in part by support provided by SHARCNET and the Digital Research Alliance of
Canada.

\bibliographystyle{plainnat}
\bibliography{refs}

\end{document}